\documentclass[11pt,a4paper]{article}
\usepackage[T1]{fontenc}
\usepackage{lmodern}
\usepackage{graphicx}
\usepackage{booktabs}
\usepackage{amsmath,amssymb}
\usepackage{enumitem}
\usepackage{microtype}
\usepackage{url}
\usepackage[hidelinks]{hyperref}
\newcommand{\doi}[1]{\url{https://doi.org/#1}}
\setlist{nosep,leftmargin=*}
\newcommand{\auroctxt}{0.75--0.80}
\newcommand{\fliptxt}{On SciFact at 32-d the lowest-margin quintile flips in 79--89\% of cases and the highest in 21--34\%; on NFCorpus, 71--91\% against 28--45\%. The full-width margin ranks the flips with AUROC 0.75--0.80 on SciFact and 0.62--0.72 on NFCorpus at 32-d, rising to 0.78--0.83 and 0.63--0.81 at 64-d.}
\hypersetup{pdftitle={Rank-1 Fails First: Lower-Tail Margins in Dimension-Reduced Dense Retrieval},pdfauthor={Noriyuki Yamamoto}}

\begin{document}

\title{Rank-1 Fails First: Lower-Tail Margins in Dimension-Reduced Dense Retrieval}
\author{Noriyuki Yamamoto\\
\normalsize GIG Intelligence, Japan\\
\normalsize\texttt{nyamamoto@gig-intelligence.jp}}
\date{}

\maketitle

\begin{abstract}
Reducing embedding dimensionality can preserve candidate retrieval while changing which document ranks first. We examine this difference in three embedding models using prefix truncation, document-fit principal component analysis (PCA), and Gaussian random projection. On the BEIR SciFact and NFCorpus collections, truncation from full width to 32 dimensions reduces Success@1 by 50--66\% relative to its original value, compared with 13--27\% for Success@100. Among queries with positive full-width relevance margins, smaller margins are associated with more frequent failures after truncation. On NFCorpus, where multiple documents can be relevant, the relevance margin predicts these failures better than the label-free top-1/top-2 score gap. At equal dimensionality, PCA retains more rank-1 success than truncation or random projection on SciFact. A separate synthetic stress test illustrates how designated-target ordering varies with dimensionality and competitor count. These results provide a query-level account of aggressive dimensionality reduction on two small collections. They support evaluating rank-1 success separately from candidate coverage and using full-width relevance margins to stratify that evaluation. The study does not compare quantization or retrieval pipelines at equal memory budgets.
\end{abstract}

\section{Introduction}
\label{sec:intro}
Dense retrieval ranks documents by embedding similarity and underlies search, question answering, and retrieval-augmented generation (RAG)~\cite{karpukhin2020dense,lewis2020rag,zhao2024dense}. Reducing the dimensionality of a stored embedding lowers its vector storage cost at fixed numerical precision, but retrieval quality depends on how the resulting ranking is used. A relevant document somewhere in the top 100 may suffice for candidate generation; a system consuming only the first result requires that document at rank~1. We study the difference between these outcomes under post-hoc dimensionality reduction.

The distinction is already reflected in coarse-to-fine retrieval: Matryoshka Representation Learning (MRL) uses short prefixes for shortlisting and larger representations for reranking~\cite{kusupati2022matryoshka}. The relationship between dimensionality and ranking margins also has a theoretical basis: Luan et al.~\cite{luan2021sparse} relate rank preservation under random projection to the normalized margin between relevant documents and competitors. Our contribution is an empirical characterization of which queries lose rank-1 success, and how that loss changes across three dimensionality-reduction operators on trained text embeddings.

The benchmark experiments cover three models and two small BEIR collections, SciFact and NFCorpus. They yield three observations:
\begin{enumerate}
\item Under truncation from full width to 32 dimensions, Success@1 loses 50--66\% of its value while Success@100 loses 13--27\% (Sect.~\ref{sec:p1}). The largest contrasts occur under aggressive reduction; these settings expose failure behavior rather than establish recommended operating widths.
\item Among queries with positive full-width relevance margin, lower-margin queries fail more often after truncation. The margin ranks these failures with AUROC~\auroctxt\ on SciFact at 32 dimensions. On NFCorpus, it exceeds a label-free top-1/top-2 score-gap baseline by 0.12--0.16 AUROC (Sect.~\ref{sec:flip}).
\item At 32 dimensions on SciFact, document-fit PCA retains more rank-1 success than truncation or random projection for all three models (Sect.~\ref{sec:ops}). Thus equal dimensionality does not imply equal ranking loss.
\end{enumerate}
A separate template-based stress test illustrates how designated-target ordering varies with dimensionality and sampled competitor count (Sects.~\ref{sec:triplets}--\ref{sec:boundary}). The benchmark results concern relevance; the synthetic test concerns ordering under a controlled construction. Together they describe the behavior of the tested reductions, without introducing a new reduction algorithm or establishing an equal-memory comparison with quantization.

\section{Related Work}
\label{sec:related}
\subsection{Dense retrieval, hard negatives, and top-rank precision.}
Dual-encoder retrieval~\cite{karpukhin2020dense} was improved by mining hard negatives and pre-training on corpora \cite{xiong2021ann,robinson2021hard,zhan2021hard,qu2021rocketqa,gao2022cocondenser}; general-purpose encoders and benchmarks such as GTR, E5, BGE, and MTEB emphasize zero-shot robustness \cite{ni2022gtr,wang2022e5,xiao2023cpack,muennighoff2023mteb,zhao2024dense}; late interaction~\cite{khattab2020colbert} and rerankers~\cite{nogueira2019bert,nogueira2020monot5} repair top-rank precision downstream. This work examines rank-1 changes when a first-stage embedding is reduced in dimensionality.

\subsection{Embedding compression and vector search.}
Matryoshka Representation Learning (MRL) trains embeddings whose prefixes remain useful and evaluates adaptive and funnel retrieval, in which low-dimensional shortlisting is followed by higher-dimensional reranking~\cite{kusupati2022matryoshka}. This already motivates separating candidate coverage from final ordering. Our experiments measure that separation for single-stage text retrieval and stratify the loss by full-width relevance margin.

The Johnson--Lindenstrauss lemma bounds pairwise-distance distortion under random projection~\cite{johnson1984jl}; locality-sensitive hashing uses collision probabilities for approximate neighbor search~\cite{indyk1998ann,andoni2006hashing}. Luan et al.~\cite{luan2021sparse} connect the dimension required for rank preservation to normalized relevance margins under random projection of inner products. Here, we evaluate truncation, PCA, and random projection of trained cosine embeddings with renormalization. Takeshita et al.~\cite{takeshita2025randomly} report that randomly dropping half the dimensions has little effect on aggregate retrieval performance. The 16--32-dimensional settings emphasized here remove a much larger fraction, so the findings concern a different reduction regime rather than contradict that result.

Product quantization, optimized product quantization, and Faiss support scalable compressed search~\cite{jegou2011pq,ge2013opq,douze2024faiss}; retrieval-oriented quantization and binary methods address storage and search efficiency~\cite{guo2020avq,yamada2021bpr,gan2023bebr,sablayrolles2019spreading}. Those methods change the precision or coding of representations, whereas this study varies dimensionality. Our equal-width comparison does not rank these alternatives at equal memory or latency budgets.

\subsection{Query performance prediction.}
Query performance prediction (QPP) estimates retrieval effectiveness without relevance judgments. Established post-retrieval work uses information gain and score-distribution statistics~\cite{zhou2007qpp,shtok2009querydrift}. The present relevance margin instead uses qrels and is evaluated as a diagnostic of subsequent rank-1 failures within a fixed set of full-width successes. The top-1/top-2 gap is a simple label-free comparator, not a comprehensive QPP baseline. The experiments therefore do not establish that relevance margins outperform stronger QPP methods.

\subsection{Geometry and downstream use.}
Intrinsic-dimension estimators~\cite{levina2004mle,facco2017twonn,ansuini2019intrinsic}, anisotropy analyses~\cite{ethayarajh2019contextual,mu2018allbuttop,gao2021simcse}, and distance-concentration results~\cite{beyer1999nearest,aggarwal2001surprising} describe embedding geometry in aggregate; the quantity here is retrieval-specific, the per-query margin. Generators are sensitive to where correct evidence appears in context~\cite{shi2024cad,liu2024lost,cuconasu2024noise,barnett2024failure}; only the retrieval stage is measured here (Sect.~\ref{sec:rag}).

\section{Margin Collapse: Definitions and Predictions}
\label{sec:framework}
Let $q$ be a query, $P(q)$ the set of relevant positives, and $N(q)$ a set of non-relevant or hard-negative competitors. Given an embedding function $f_D(\cdot)$ of dimension $D$, cosine similarity is $s_D(q,d)=\langle \hat f_D(q),\hat f_D(d)\rangle$ on $L_2$-normalized vectors. The best-positive and strongest-negative scores are
\begin{equation}
  s_D^+(q)=\max_{p\in P(q)} s_D(q,p), \qquad s_D^-(q)=\max_{n\in N(q)} s_D(q,n),
\end{equation}
and the query-level retrieval margin is
\begin{equation}
  m_D(q)=s_D^+(q)-s_D^-(q).
  \label{eq:margin}
\end{equation}
For Success@1 (any relevant document at rank~1) on a fixed candidate set with no ties, $\mathrm{Success@1}(D)=\Pr_q[m_D(q)>0]$ exactly. This identity motivates separating post-reduction success from prediction using full-width scores. We examine three empirical predictions:
\par\medskip\noindent\textbf{P1: Top-rank/coarse-rank decoupling.} Success@1 should degrade earlier than depth-$k$ success when compression reduces local margins but keeps relevant documents within the candidate set.
\par\medskip\noindent\textbf{P2: Pre-compression margin ranks the flips.} Among queries with $m_{D_{\max}}(q)>0$, those with small full-width margin should be the ones that fail after compression. A uniform leftward shift of the margin distribution would also push its lower quantiles across zero first, so the aggregate $p_{10}$ curve alone does not establish this; it must be tested per query, with the set of full-width successes fixed before any compressed result is examined (Sect.~\ref{sec:flip}).
\par\medskip\noindent\textbf{P3: Competition-dependent failure boundary.} The smallest tested dimension meeting a fixed target-first rate should rise with the number of local competitors.

\section{Experimental Setup}
\label{sec:setup}
\subsection{Embedding Models}
\label{sec:models}
Three embedding models with different training regimes and native widths (1536, 768, 1024) are used. \textsc{te3-small} is OpenAI \texttt{text-embedding-3-small}, embedded once at 1536-d through the API; reduced widths are obtained by post-hoc prefix truncation and renormalization, which OpenAI's documentation describes as equivalent to its \texttt{dimensions} parameter~\cite{openai2024embeddings}. Numerical identity with API-side output was not verified. \textsc{BGE-base} (\texttt{bge-base-en-v1.5}~\cite{xiao2023cpack}) is contrastively trained without Matryoshka loss; prefix truncation is not a trained operation for it. \textsc{mxbai-large} (\texttt{mxbai-embed-large-v1}~\cite{mxbai2024}) is Matryoshka-trained. Queries carry each model's documented retrieval instruction (BGE and mxbai: ``Represent this sentence for searching relevant passages:''; te3: none); documents carry none. Documents concatenate title and body. The open-model pipeline caps inputs at 512 tokens; the API pipeline caps input strings at 8{,}000 characters. All embeddings are $L_2$-normalized after any operator and scored by cosine similarity; no fine-tuning or reranking is applied. Widths are 16, 32, 48, 64, 96, 128, 256, 512, 768, 1024, and 1536, filtered to each model's native width.

\subsection{Dimensionality-Reduction Operators}
\label{sec:setup-ops}
Three operators are applied post hoc to the same full-width embeddings. \emph{Truncation} keeps the first $D$ coordinates. \emph{PCA} (scikit-learn, centered) is fit on the document embeddings of the corpus being evaluated, with no relevance labels; the document mean is subtracted from queries and documents alike before projection onto the $D$ leading components. \emph{Random projection} (RP) multiplies by a Gaussian matrix with entries $\mathcal{N}(0,1/D)$; BEIR results average 3 seeds, triplet results 20. Every operator is followed by $L_2$ renormalization. Truncation is coordinate selection and RP a dense random map; any resemblance between them is empirical. PCA adapts to the corpus without labels, a fit the other two lack. The three are compared on one question: at equal width, does rank-1 loss depend on how the dimensions were removed?

\subsection{Benchmarks}
\label{sec:setup-beir}
BEIR SciFact (5,183 abstracts, 300 test claims) and NFCorpus (3,633 documents, 323 test queries) are used~\cite{thakur2021beir,wadden2020scifact,boteva2016nfcorpus}. SciFact has one relevant document for most queries; NFCorpus has many (38 on average). Relevance is any qrels grade $>0$; queries without a judged relevant document are excluded. Success@$k$ (at least one relevant document in the top $k$) is reported at $k\in\{1,10,100,1000\}$; it equals Recall@$k$ when exactly one document is relevant, and standard Recall@100 is reported for NFCorpus. The top 1000 is 19\% (SciFact) and 28\% (NFCorpus) of these small corpora, so Success@1000 is a near-ceiling indicator and the informative comparison is Success@1 against Success@10 and Success@100. BEIR judgments are sparse: the per-query margin $m(q)=\max_{p\in P(q)}s(q,p)-\max_{d\notin P(q)}s(q,d)$ treats every unjudged document as a competitor, some of which may be relevant, and individual competitors are not interpreted. The full corpus is the candidate pool.

\subsection{Directionally Opposed Template Pairs}
\label{sec:setup-triplets}
For a controlled ordering stress test, 1{,}500 English triplets $(q,p,n)$ are generated from a template (Appendix~\ref{app:dataset}): the query states a decision problem (topic, role, factors, threshold) and asks for a recommendation; $p$ and $n$ repeat that context verbatim and append conclusions of opposite direction (adopt vs.\ avoid). The query does not encode which direction is correct, so $p$ is \emph{not} a semantically verified relevant document and $n$ is not a verified non-relevant one. The triplets are used accordingly: as a stress test of the fraction of pairs with $s_D(q,p)>s_D(q,n)$, with the affirmative $p$ designated as the target. This target-first rate is neither retrieval accuracy nor agreement with the full-width ordering; no benchmark-level conclusion is drawn from it.

\subsection{Local Competition Boundary}
\label{sec:setup-boundary}
For each query and each width $D$, the $M{=}200$ nearest triplet negatives at that width form a reservoir; $H\in\{1,\dots,200\}$ competitors are drawn from it without replacement and the target's rank-1 status is recorded, averaged over 30 draws (Appendix~\ref{app:protocol}). The reservoir is fixed across $H$ at a given $D$ but is rebuilt at each $D$, so candidates and scores both change with width. If $b_D(q)$ competitors in the reservoir tie or outscore the target, the success probability is exactly $\binom{M-b_D(q)}{H}/\binom{M}{H}$; that success falls with $H$ is therefore a property of sampling, and the informative quantity is how $b_D(q)$ grows as $D$ shrinks.

\section{Results}
\label{sec:results}

\subsection{Top-Rank Selection Fails First (P1)}
\label{sec:p1}
\begin{figure}[htbp]
  \centering
  \includegraphics[width=\textwidth]{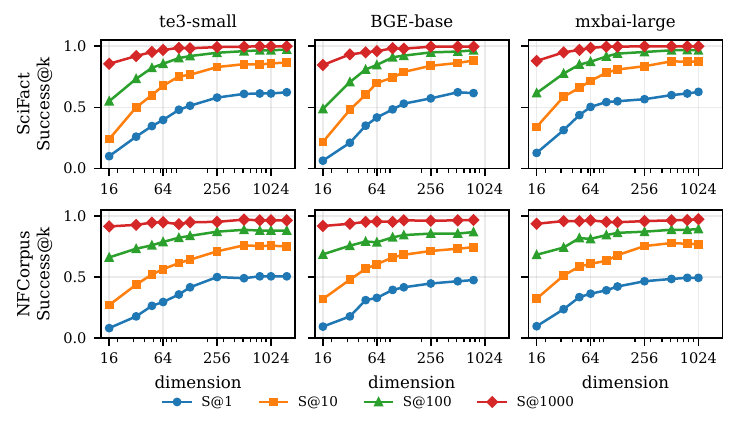}
  \caption{Success@$k$ under truncation for three models (columns) on SciFact and NFCorpus (rows). Success@1 degrades far earlier and more steeply than Success@100 and Success@1000 in every panel. Curves end at each model's full width (768, 1024, 1536).}
  \label{fig:p1}
\end{figure}

\begin{table}[htbp]
\centering
\caption{Relative loss between full width and 32 dimensions under truncation. Top-rank success loses 50--66\%; Success@100 loses 13--27\%; Success@1000, a near-ceiling indicator on these small corpora, loses 2--8\%.}
\label{tab:drop}
\footnotesize\setlength{\tabcolsep}{4pt}
\setlength{\tabcolsep}{3pt}
\begin{tabular}{l l r r r r r r}
\toprule
Model & Dataset & $D_{\max}$ & S@1 ($D_{\max}$) & S@1 (32) & $\Delta$S@1 & $\Delta$S@100 & $\Delta$S@1000 \\
\midrule
te3-small & SciFact & 1536 & 0.623 & 0.260 & 58\% & 25\% & 8\% \\
te3-small & NFCorpus & 1536 & 0.508 & 0.180 & 65\% & 17\% & 4\% \\
BGE-base & SciFact & 768 & 0.617 & 0.210 & 66\% & 27\% & 6\% \\
BGE-base & NFCorpus & 768 & 0.477 & 0.180 & 62\% & 13\% & 3\% \\
mxbai-large & SciFact & 1024 & 0.627 & 0.313 & 50\% & 20\% & 5\% \\
mxbai-large & NFCorpus & 1024 & 0.495 & 0.238 & 52\% & 17\% & 2\% \\
\bottomrule
\end{tabular}
\end{table}

Figure~\ref{fig:p1} and Table~\ref{tab:drop} give the first result: in every model--dataset combination Success@1 falls first and fastest. From full width to 32 dimensions on SciFact the relative loss is 58\%, 66\%, and 50\% for te3-small, BGE-base, and mxbai-large; Success@10 loses 33--46\% and Success@100 20--27\%. NFCorpus shows the same ordering (Success@1: 52--65\%; Success@100: 13--17\%), and its standard Recall@100 falls from 0.34--0.37 to 0.17--0.19: about half of full-width Recall@100 is retained, while rank-1 success retains only 35--48\% of its full-width value. Success@1000 stays within 2--8\% of full width, but on these corpora the top 1000 is a fifth to a quarter of the collection, so it mostly certifies that one relevant document remains in a very large candidate set. The three models reach nearly identical full-width Success@1 on each dataset (0.62--0.63 SciFact, 0.48--0.51 NFCorpus), providing comparable starting performance for measuring compression sensitivity. NFCorpus shows the same failure order despite its different relevance structure. Paired bootstrap intervals for the full-to-32 drop (Table~\ref{tab:ci}) all exclude zero.

The aggregate 10th-percentile qrels margin is negative at every width because 38--52\% of queries already fail at rank~1 at full width. Away from ties, the median crosses zero where Success@1 passes 0.5 (64--128-d), as implied by Sect.~\ref{sec:framework}. To isolate losses introduced by reduction, the next analysis follows queries that succeed at full width.

\subsection{Pre-Compression Margin Ranks Which Queries Flip (P2)}
\label{sec:flip}
\begin{figure}[htbp]
  \centering
  \includegraphics[width=\textwidth]{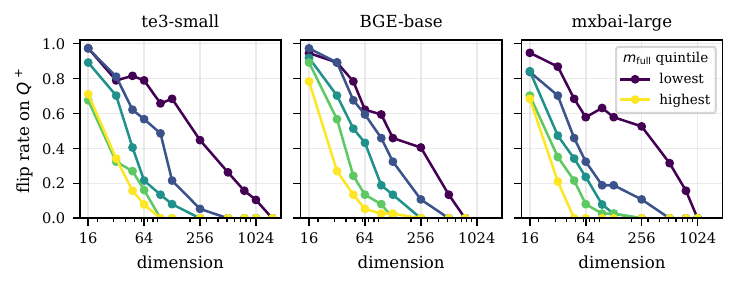}
  \caption{SciFact, truncation. Among strict full-width successes ($Q^+=\{q:m_{D_{\max}}(q)>0\}$), the fraction that fail at width $D$, split by quintile of the \emph{full-width} margin $m_{D_{\max}}(q)$. Quintiles and $Q^+$ are fixed from full-width scores before any compressed result is used. NFCorpus follows the same pattern (see text).}
  \label{fig:flip}
\end{figure}

\begin{table}[htbp]
\centering
\caption{Predicting failure at 32-d under truncation on strict full-width successes $Q^+$. Predictors: full-width qrels margin ($m$) and label-free top-1/top-2 gap. Paired class-stratified bootstrap 95\% intervals use 2{,}000 resamples. The gap AUROC is a point estimate; the final column reports the AUROC difference $m-$gap with a paired interval.}
\label{tab:auroc}
\footnotesize
\setlength{\tabcolsep}{3pt}
\begin{tabular}{l l r l r l}
\toprule
Model & Data & $|Q^+|$ & AUROC $m$ & Gap & $m-$gap \\
\midrule
te3-small & SciFact & 187 & 0.75 [0.67, 0.82] & 0.74 & 0.014 [-0.001, 0.034] \\
te3-small & NFCorpus & 164 & 0.66 [0.57, 0.75] & 0.51 & 0.156 [0.065, 0.253] \\
BGE-base & SciFact & 185 & 0.80 [0.72, 0.86] & 0.77 & 0.021 [0.002, 0.047] \\
BGE-base & NFCorpus & 152 & 0.62 [0.51, 0.72] & 0.49 & 0.124 [0.030, 0.222] \\
mxbai-large & SciFact & 188 & 0.77 [0.69, 0.83] & 0.76 & 0.009 [-0.0003, 0.022] \\
mxbai-large & NFCorpus & 158 & 0.72 [0.64, 0.79] & 0.57 & 0.147 [0.061, 0.235] \\
\bottomrule
\end{tabular}
\end{table}

P2 asks whether the margin measured at full width ranks the risk of failure after truncation. Figure~\ref{fig:flip} and Table~\ref{tab:auroc} fix $Q^+=\{q:m_{D_{\max}}(q)>0\}$, the strict full-width successes, and split them into quintiles of full-width margin. \fliptxt\ The label-free top-1/top-2 gap, which a deployment could compute without qrels, is compared in Table~\ref{tab:auroc}. On SciFact the two differ by at most 0.03 AUROC. For a query with exactly one relevant document ranked first, the two predictors coincide by construction. On NFCorpus the first two documents can both be relevant: the qrels margin outperforms the gap by 0.12--0.16 AUROC at 32-d, with paired intervals excluding zero in all three models. This supports the value of labels on this multi-relevant collection, without establishing a universal limit for label-free predictors. Negative-margin queries (38--52\%) are reported separately. Two zero-margin queries each for BGE-base and mxbai-large on NFCorpus are also excluded from $Q^+$ but retained in aggregate evaluation; ties use cached document order. The NFCorpus comparison shows why relevance information matters in this analysis: a small gap between two relevant documents need not imply vulnerability to a non-relevant competitor. The observed AUROCs describe the evaluated queries; no transferred threshold or calibrated failure probability is estimated.

\subsection{At Equal Width, the Operator Matters}
\label{sec:ops}
\begin{figure}[htbp]
  \centering
  \includegraphics[width=\textwidth]{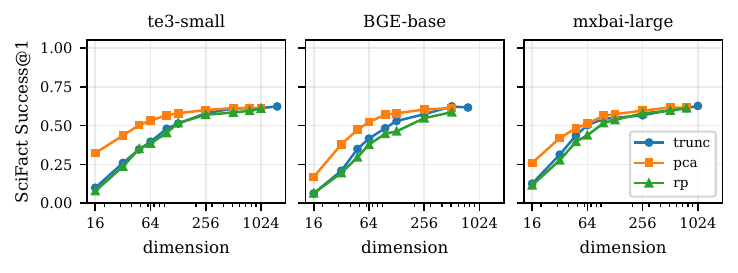}
  \caption{SciFact Success@1 under three dimensionality-reduction operators at equal nominal width. PCA fit on documents loses less rank-1 success at 16--32 dimensions than truncation or random projection; the paired RP$-$truncation intervals at 32-d include zero (Table~\ref{tab:ci}). Only truncation includes the unchanged full-width endpoint.}
  \label{fig:ops}
\end{figure}

Figure~\ref{fig:ops} holds nominal width fixed and varies how the dimensions were removed. On SciFact at 32 dimensions PCA reaches Success@1 of 0.44, 0.38, and 0.42 for te3-small, BGE-base, and mxbai-large against 0.26, 0.21, and 0.31 for truncation; at 16 dimensions the gaps are larger (0.32 vs.\ 0.10, 0.17 vs.\ 0.06, 0.26 vs.\ 0.13). The paired PCA$-$truncation differences at 32-d are positive with 95\% intervals excluding zero on SciFact for all three models and on NFCorpus for te3-small and BGE-base; for mxbai-large on NFCorpus the interval includes zero ($+0.02$, $[-0.03,+0.07]$; Table~\ref{tab:ci}). The RP$-$truncation interval at 32-d includes zero in all six conditions. These intervals leave the direction of the difference unresolved; they do not establish equivalence. PCA$-$RP 95\% intervals on SciFact are $[0.153,0.246]$, $[0.136,0.232]$, and $[0.099,0.188]$, respectively. PCA does not preserve full-width performance---te3-small still loses 30\% relative at 32-d under PCA---but on SciFact it loses markedly less than the other two operators. The same ordering holds on the triplets for te3-small (0.98 vs.\ 0.82).

Two further observations are empirical. For BGE-base, the only model without Matryoshka training, truncation and random projection are close on SciFact at every width (0.21 vs.\ 0.20 at 32-d) but differ on the triplets (0.50 vs.\ 0.58), so this is corpus-dependent rather than an equivalence. For the two MRL-style models truncation sits above random projection (0.26 vs.\ 0.24; 0.31 vs.\ 0.28) and below PCA; since the models also differ in size and data, this is consistent with Matryoshka training helping truncation but does not isolate it. PCA combines corpus-dependent projection with centering and renormalization. Since there is no centering-only control, the experiment cannot attribute the gain specifically to retaining particular directions. It does establish that this complete PCA procedure retains more rank-1 success on SciFact at the same output width. The smaller gain for mxbai-large on NFCorpus shows that the benefit depends on the model and collection.

\subsection{The Lower Tail on Directionally Opposed Pairs}
\label{sec:triplets}

The template pairs give a directly measurable target--competitor margin under the fixed construction. For te3-small the target-first rate is 0.79--0.87 at 16--128-d and 0.95--0.97 from 256-d up, non-monotone in between; the 10th-percentile margin moves from $-0.004$ at 32-d to $+0.005$ at 1536-d while the median stays positive throughout. The negative lower quantile alongside a positive median illustrates why average ordering can conceal failures on some pairs. The query-level association on judged benchmarks is evaluated separately in Sect.~\ref{sec:flip}.

The target preference is model-dependent. te3-small places the affirmative target first in 97\% of pairs at full width ($p_{10}$ margin $+0.005$); BGE-base and mxbai-large do so in 64\% and 68\% ($p_{10}$ margin about $-0.017$). Under truncation to 32-d these rates become 82\%, 50\%, and 67\%, respectively. These rates quantify designated-target preference under the construction in Sect.~\ref{sec:setup-triplets}. Only te3-small has a positive lower tail at full width whose zero crossing this stress test can illustrate. The affirmative-target convention may itself affect the rates (Appendix~\ref{app:dataset}).

\subsection{More Competitors Raise the Required Width (P3)}
\label{sec:boundary}
\begin{figure}[htbp]
  \centering
  \includegraphics[width=0.76\textwidth]{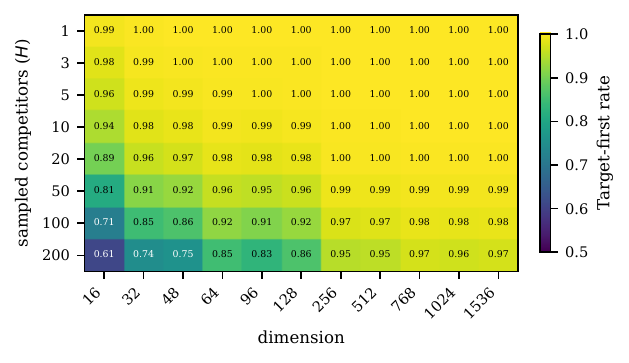}
  \caption{Designated-target-first rate (te3-small) as a function of dimension and number of sampled local competitors $H$. Larger $H$ moves the collapse to higher dimensions.}
  \label{fig:boundary}
\end{figure}

Figure~\ref{fig:boundary} shows the competition test for te3-small. That success falls with $H$ at fixed width follows from sampling (Sect.~\ref{sec:setup-boundary}); the result is the interaction with width. Using unrounded rates and a 0.95 target, the smallest tested width meeting it is 16-d for $H{\le}5$, 32-d for $H{=}10$ and $20$, 64-d for $H{=}50$, 256-d for $H{=}100$, and 512-d for $H{=}200$. These are grid minima, not monotone guarantees at every larger width: the number of reservoir negatives that outscore the target grows as width shrinks, and more competitors make any given count more likely to be drawn. Both open models show the same gradient at lower levels (mxbai-large: 0.14 at 16-d/$H{=}200$, 0.47 at 1024-d/$H{=}200$).

\section{Discussion}
\label{sec:discussion}
\subsection{Interpreting the Diagnostic}
The benchmark results connect three measurements: candidate coverage, rank-1 success, and full-width relevance margin. At 32 dimensions, Success@100 remains comparatively high while rank-1 success falls sharply; among full-width successes, the losses are concentrated in lower-margin queries. Margin stratification therefore adds information about which queries are vulnerable beyond an aggregate effectiveness score.

A direct comparison of full-width and reduced-width rankings is also useful and requires no labels. It measures ranking agreement, however, rather than relevance loss: a changed first result can still be relevant, and an unchanged result can remain non-relevant. With relevance judgments, directly measuring reduced-width Success@1 is the primary evaluation. The margin analysis complements that measurement by grouping queries according to their initial separation from non-relevant competitors. It is not a replacement for evaluating the intended reduced representation.

\subsection{Operating Range and Resource Budgets}
The largest contrasts occur at 16--32 dimensions, corresponding to aggressive reduction from native widths of 768--1536. The reported sweeps also include larger widths, where losses and operator differences generally narrow. Consequently, the strongest low-width results should not be read as typical degradation at every operating point or as a recommendation to deploy a 32-dimensional first-stage retriever without reranking.

Equal width isolates an operator comparison at fixed output dimensionality. It is not a complete resource comparison: PCA requires fitting and a projection, and quantization uses different bits per coordinate or code. For example, a 32-dimensional float32 vector and a 1024-bit binary code both occupy 128 bytes before index and model overhead. Their retrieval quality and rescoring costs are not evaluated here. Likewise, the experiments do not measure latency, index memory, or the effectiveness of an adaptive retrieval pipeline.

\subsection{Retrieval-Stage Risk for RAG}
\label{sec:rag}
In the evaluated truncation experiments, small full-width relevance margins identify queries more vulnerable to rank-1 retrieval errors. The template pairs illustrate sensitivity to opposing conclusions, but their missing semantic labels prevent interpreting their order as an evidence-selection error. Whether it changes a generated answer depends on context budget, retrieval depth, reranking, and the generator's tolerance to misordered evidence~\cite{shi2024cad,liu2024lost,cuconasu2024noise,barnett2024failure}, none of which is measured here.

\subsection{Limitations}
\paragraph{Coverage.} The two BEIR collections are small, English, scientific or medical, and sparsely judged. Unjudged documents may be relevant, and Success@1000 covers 19--28\% of each corpus. Generalization to large collections and densely judged test sets remains untested. The three models differ in architecture, training data, and objectives; the comparison does not isolate the effect of Matryoshka training.
\paragraph{Comparisons.} Quantization, learned reductions such as autoencoders, approximate indexes, and equal-memory pipelines are outside the experiment. The label-free comparator is the top-1/top-2 gap; stronger QPP methods are not tested. A centering-only control is also absent, so the source of PCA's gain cannot be separated into centering and projection effects.
\paragraph{Synthetic construction.} The template pairs share most of their text, deliberately creating nearby competitors that need not resemble naturally occurring documents. Their targets always use affirmative conclusions and have no semantic ground truth. The competition reservoir is rebuilt at each width, so candidate identities and scores change together. These tests illustrate designated-target ordering rather than validate benchmark relevance or end-to-end RAG behavior.

\section{Conclusion}
This study documents rank-1 losses under aggressive dimensionality reduction in three embedding models on SciFact and NFCorpus. Under truncation from full width to 32 dimensions, Success@1 loses 50--66\% of its value while Success@100 loses 13--27\%. Among queries that succeed at full width, smaller relevance margins are associated with more frequent failures, and on NFCorpus those margins are more informative than the top-1/top-2 score gap. At equal width on SciFact, the tested PCA procedure retains more rank-1 success than truncation or random projection.

The empirical lesson is to evaluate candidate coverage and first-result relevance separately, and to use full-width relevance margins to examine how reduction affects different queries. The synthetic stress test provides an illustration of ordering sensitivity to competitor count. These observations are bounded by the tested models, collections, operators, and widths; they establish neither a universal minimum dimension nor an optimal compression strategy.

\appendix
\section{Controlled Triplet Template}
\label{app:dataset}
Each triplet is instantiated from a fixed template with slots for topic (six families), role, eight key factors from a fixed vocabulary, and a threshold; the query ends ``We need a justified recommendation under these constraints.'' $p$ and $n$ repeat the query context verbatim and append ``Conclusion: \ldots\ Reason: \ldots'' with opposite polarity (e.g.\ \emph{the system should proceed with this approach} vs.\ \emph{the recommendation is to avoid moving forward}). The query does not state which conclusion is warranted, so $p$ is the designated target of an ordering test rather than a verified relevant document. The target is always the affirmative conclusion, so a preference for affirmative phrasing would raise target-first rates independent of semantics; the rates in Sect.~\ref{sec:triplets} should be read with that in mind. No identifiers or role labels appear in the text. The instantiated triplets and template generator are not included with this preprint.

\section{Local Competition Protocol}
\label{app:protocol}
At each width $D$: embed and $L_2$-normalize; for each query keep the $M{=}200$ nearest of the 1{,}500 negatives as its reservoir; for each $H$ draw $H$ competitors without replacement and record whether the target outranks all of them; average over 30 draws. The reservoir is fixed across $H$ but rebuilt at each $D$. Drawing rather than taking the top-$H$ avoids always including the strongest negative at $H{=}1$. With $b_D(q)$ reservoir competitors tying or outscoring the target, the exact success probability is $\binom{M-b_D(q)}{H}/\binom{M}{H}$.

\section{Uncertainty, Additional Metrics, and Reproducibility}
\label{app:repro}
\begin{table}[htbp]
\centering
\caption{Query-level paired bootstrap 95\% intervals (2{,}000 resamples) for the headline comparisons at 32 dimensions.}
\label{tab:ci}
\footnotesize
\setlength{\tabcolsep}{2.5pt}
\begin{tabular}{l l r r r}
\toprule
Model & Data & $\Delta$S@1 full$\to$32 & PCA$-$trunc & RP$-$trunc \\
\midrule
te3-small & SciFact & $+0.36$ [0.31,\,0.42] & $+0.18$ [0.13,\,0.23] & $-0.02$ [-0.06,\,0.02] \\
te3-small & NFCorpus & $+0.33$ [0.27,\,0.38] & $+0.17$ [0.11,\,0.22] & $-0.01$ [-0.06,\,0.03] \\
BGE-base & SciFact & $+0.41$ [0.35,\,0.46] & $+0.17$ [0.11,\,0.23] & $-0.01$ [-0.05,\,0.02] \\
BGE-base & NFCorpus & $+0.30$ [0.24,\,0.35] & $+0.09$ [0.04,\,0.15] & $-0.01$ [-0.04,\,0.03] \\
mxbai-large & SciFact & $+0.31$ [0.26,\,0.37] & $+0.11$ [0.05,\,0.16] & $-0.04$ [-0.08,\,0.01] \\
mxbai-large & NFCorpus & $+0.26$ [0.20,\,0.31] & $+0.02$ [-0.03,\,0.07] & $-0.03$ [-0.07,\,0.01] \\
\bottomrule
\end{tabular}
\end{table}
nDCG@10 and MRR@10 under truncation move with Success@1. On SciFact from full width to 32-d, nDCG@10 falls from 0.73 to 0.36 (te3-small), 0.74 to 0.33 (BGE-base), and 0.74 to 0.43 (mxbai-large); MRR@10 falls from 0.70 to 0.32, 0.29, and 0.39, and at 32-d PCA recovers it to 0.53, 0.47, and 0.52 against 0.30, 0.26, and 0.35 for random projection. On NFCorpus MRR@10 falls from 0.57--0.59 to 0.26--0.32. Table~\ref{tab:ci} resamples paired queries with RP success averaged per query over the three fixed seeds of Fig.~\ref{fig:ops}, so it conditions on those seeds; Table~\ref{tab:auroc} resamples flip and non-flip queries separately, pairing both predictors per draw. Intervals are pointwise, without multiplicity adjustment. Settings: BEIR test splits; grade $>0$; input limits and instructions as in Sect.~\ref{sec:models}; document-fit centered PCA; ties by cached document order; $M{=}200$, 30 draws. \paragraph{Artifact availability.} This preprint includes the manuscript sources and the figure and table files used to present the reported results. The instantiated triplets, evaluation scripts, per-query outputs, figure-generation code, embedding caches, and template generator are not included with this version. This limits independent reproduction of the synthetic tests and exact numerical results beyond the procedures described above.

\clearpage
\bibliographystyle{splncs04}
\bibliography{references}

\end{document}